\documentclass[11pt,a4paper]{article}
\usepackage[T1]{fontenc}
\usepackage[american]{babel}
\usepackage{amsmath,amssymb}
\usepackage[margin=25mm]{geometry}
\usepackage{graphicx}
\usepackage[hidelinks]{hyperref}
\newcommand*{\defeq}{\stackrel{\text{def}}{=}}
\newcommand{\Vect}[1]{\boldsymbol{\mathrm{#1}}{}}
\newcommand{\dd}{\mathrm{d}}
\newcommand{\ii}{\mathrm{i}}
\DeclareMathOperator{\Ai}{Ai}
\DeclareMathOperator{\tr}{tr}
\DeclareMathOperator{\sgn}{sgn}

\title{Continualized description of wave propagation from a point perturbation in a harmonic square lattice}
\author{Sergei D. Liazhkov$^{1,2,3}$\\[0.5ex]
\small $^1$Peter the Great Saint-Petersburg Polytechnic University, St. Petersburg, Russia\\
\small $^2$Institute for Problems in Mechanical Engineering of the Russian Academy of Sciences,  St. Petersburg, Russia\\
\small $^3$Yaroslav-the-Wise Novgorod State University, Veliky Novgorod, Russia}
\date{\today}
\begin{document}
\maketitle
\begin{abstract}
We propose an approximate form of the fundamental solution for the velocity in an infinite two-dimensional monoatomic harmonic square lattice. To this end, we generalize the
approach to continualization developed in~[\textit{Gavrilov, S.N. IJMHT 194, 123019 (2022)}]
for a one-dimensional harmonic chain based on the stationary phase approximation at the moving front. Along regular rays inside the
front, the leading velocity amplitude is shown to decay as~$t^{-1}$~(where~$t$ is time). On the inner
front, the phase Hessian becomes singular, and the classical stationary phase approximation therefore
fails. However, an analysis of the degenerate phase yields finite
amplitudes on the front. The decay rate
is determined by the type of singularity in the Arnold classification:
the leading velocity amplitude decays as~$t^{-5/6}$ at a fold and as~$t^{-3/4}$ at a cusp.
We obtain explicit amplitudes along the smooth fold branch and at the diagonal cusp, together with leading uniform local Airy and Pearcey profiles, whose coefficients are expressed directly in terms of the lattice dispersion relation.
\end{abstract}


\section{Introduction}\label{SECT1}

Heat is known to propagate as a wave in pure dielectric crystals at low temperatures. 
Experimental observations of this are reported, e.g., in solid helium~\cite{MezhovDeglin1966,MezhovDeglin1967,Ackerman1966}, solid hydrogen~\cite{Zholonko1992}, quartz~\cite{VonGutfeld1964}, and sodium fluoride~\cite{McNelly1970}.
The experiments regularly demonstrate anisotropy of heat propagation in crystal lattices in appropriate regime. The reason for the anisotropy is the different directions of the group velocity~(responsible for energy transport) and wave vectors. 
As a result, energy flux concentrates along preferred crystallographic directions. This phenomenon is known as phonon focusing~\cite{Wolfe,HurleyWolfe}.
Even in simple discrete scalar models, a localized initial disturbance spreads into an anisotropic energy distribution, as illustrated by the energy ellipsoid and wave-front analysis in~\cite{Baimova2024}.
\par There is a well-established theory, allowing description of ballistic heat propagation in the frameworks of the continuum elastodynamics~\cite{Wolfe}. However, the continuum description faces several problems. One of these is an encounter of sharp mathematical singularities on wave fronts.
In particular, for a harmonic square lattice subjected to a point thermal perturbation, a continuum solution for the kinetic temperature is shown to diverge along an inner singular curve inside the acoustic front~\cite{KuzkinKrivtsov}.
Analogous ray singularities appear in steady-state kinetic temperature profiles under stochastic point heating in damped square~\cite{GavrilovKrivtsov2020} and graphene~\cite{GavrilovKrivtsov2022} lattices. In the conclusions of this work possible key to resolve this problem is mentioned, namely, to generalize the refined continualization method, based on asymptotics  developed in~\cite{Gavrilov2022} for harmonic chains and further extended to inhomogeneous chains~\cite{Gavrilov2023, Gavrilov2024, Liazhkov2026}.
Here we start directly from the exact discrete fundamental solution for the particle velocity in a two-dimensional harmonic square lattice and evaluate its large-time asymptotics along regular rays, along the smooth fold curve of the inner front, and at the diagonal cusp.
\par Several structural elements of the square-lattice problem are already established in the literature.
In~\cite{KuzkinKrivtsov} equation for the explicit curve of the inner singular front was derived. In~\cite{Schultz1998,CueninIkromov2021,BiChengHua}, the fold and cusp singularities of the dispersion surface were analyzed and the temporal decay orders~$t^{-5/6}$ and~$t^{-3/4}$ at the fold and cusp, respectively, were established. Building on these results, the present paper develops a complete quantitative asymptotic description of the velocity field on and near the inner caustic.
Along the entire smooth fold branch of the inner front, we derive an explicit closed-form normalized amplitude.
At the diagonal corners where all stationary waves coalesce, we obtain the explicit cusp amplitude and its phase shift.
To connect the singular fronts smoothly with the adjacent regular regions, we construct the leading uniform local transitional profiles, namely, an Airy profile across the smooth fold and a Pearcey profile in the neighborhood of the diagonal cusp with all scaling coefficients expressed explicitly in terms of derivatives of the lattice phase.
\par Explicit front asymptotics is motivated by integrity in ballistic transport, as, for example, recent analysis shows that thermoelastic deformations grow at wave fronts~\cite{TrunovaKuzkin2025}.
Finite analytical estimates of the velocity field and the local caustic structure provide a quantitative basis for regularizing front singularities in continuum descriptions of ballistic heat transport. The present paper may serve as a reference for further advances in lattice dynamics theory in this area.

\section{Initial-value problem and exact solution}\label{SECT2}

\par
\begin{figure}[h!]
    \centering
    \includegraphics[width=0.55\textwidth]{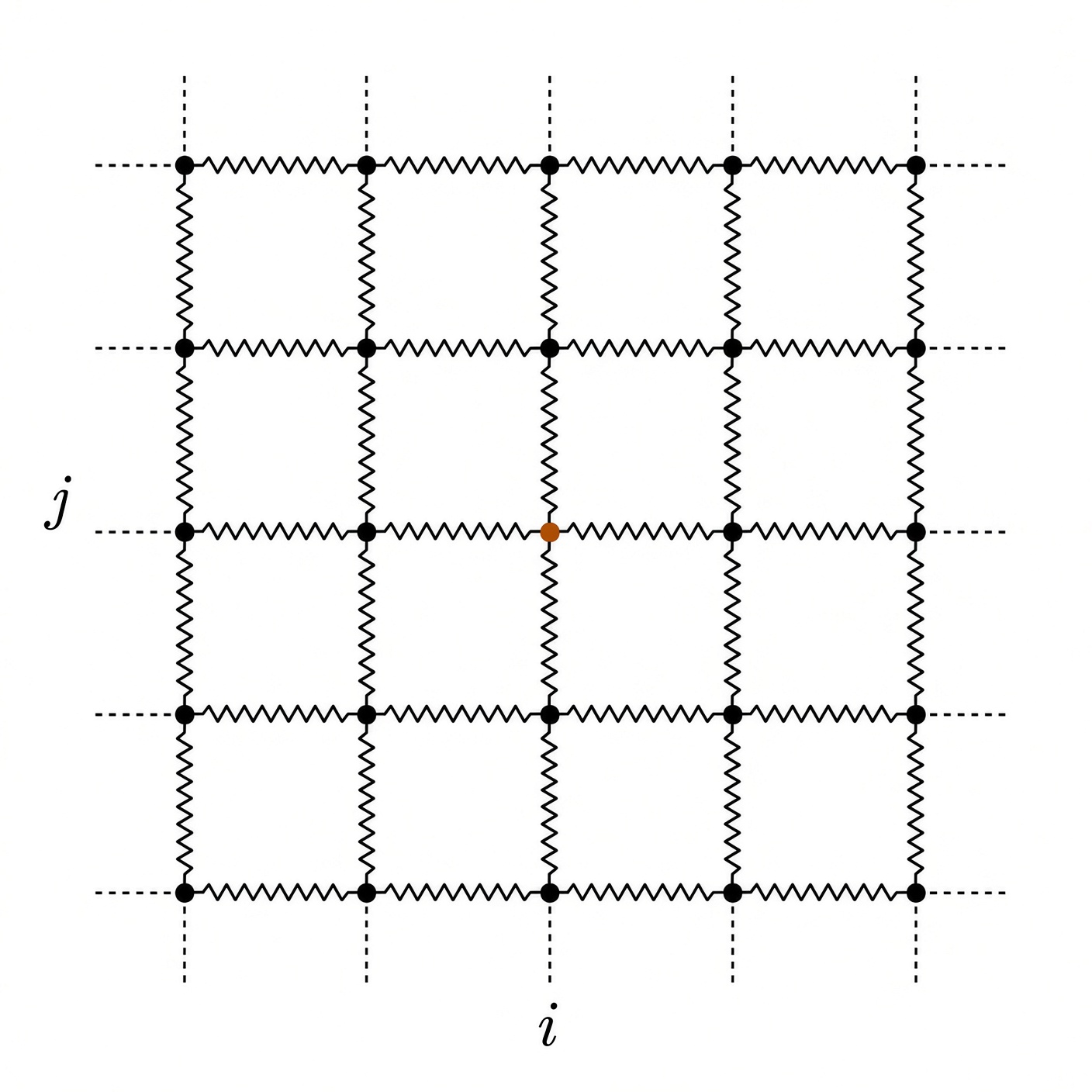}
    \caption{A square lattice. The initially perturbed particle is shown by the distinct color.}
    \label{fig1}
\end{figure}

 Consider out-of-plane oscillations of an infinite stretched scalar harmonic square lattice~(see Fig.~\ref{fig1}).
Let~$u_{i,j}(t)$ and $v_{i,j}(t)=\dot{u}_{i,j}$ denote the displacement and velocity
of the particle at site~$\Vect{x}_{i,j}=(i\;j)^{\top}$, with~$i,j\in\mathbb{Z}$, respectively (indices~$i$ and~$j$ denote horizontal and vertical particle positions, and~$\top$ stands for the transpose). Each particle
has mass~$m$, and each bond has stiffness~$c$. Assuming the nearest neighbor interaction of the particles only, we write the dynamical equations of motion:
\begin{equation}\label{DYNEQ}
 \dot v_{i,j}=\omega_{\mathrm e}^2
(u_{i+1,j}+u_{i-1,j}+u_{i,j+1}+u_{i,j-1}-4u_{i,j}),
 \quad \omega_{\mathrm e}\defeq\sqrt{c/m},
\end{equation}
where~$\omega_\mathrm{e}$ is a frequency of the particle as a single oscillator. Initially, all displacements are zero, and only the particle at the origin
has a nonzero velocity:
\begin{equation}\label{IC}
 u_{i,j}(0)=0,\qquad v_{i,j}(0)=V^0\delta_{i,0}\delta_{j,0}.
\end{equation}
Following~\cite{Kuzkin2019}, we solve~Eqs.~(\ref{DYNEQ})--(\ref{IC}) by using the direct and inverse discrete Fourier transforms:
\begin{equation}\label{D_I_DFT}
 \widehat u(t,\Vect{k})\defeq \sum_{i,j\in\mathbb Z}u_{i,j}
 e^{\ii\Vect{k}\cdot\Vect{x}_{i,j}},\qquad
 u_{i,j}(t)\defeq\int_{\Vect{k}}\widehat u\;
 e^{-\ii\Vect{k}\cdot\Vect{x}_{i,j}}\dd\Vect{k},
\end{equation}
\begin{equation}\label{WV_INTEGRAL}
\int_{\Vect{k}}...\;\dd\Vect{k}\defeq \frac{1}{4\pi^2}\iint_{-\pi}^\pi ...\; \dd k_1 \dd k_2,
\end{equation}
where~$k_1$ and~$k_2$ are wavenumbers, corresponding to the horizontal and vertical directions respectively; $\Vect{k}=(k_1\; k_2)^\top$ is the wave vector. 
The initial-value problem with respect to~$\hat{u}$ is 
\begin{equation}\label{HAT_U_EQV}
\ddot{\hat{u}}+\omega^2(\Vect{k})\hat{u}=0,\quad \hat{u}(0,\Vect{k})=0,\quad \dot{\hat{u}}(0,\Vect{k})=V^0,
\end{equation}
where
\begin{equation}\label{DISP_REL}
 \omega(\Vect{k})\defeq 2\omega_{\mathrm e}\sqrt{\sin^2\frac{k_1}{2}+\sin^2\frac{k_2}{2}}
\end{equation}
is the dispersion relation corresponding to the pass-band, whereas
\begin{equation}\label{HAT_U_SOL}
\dot{\hat{u}}=V^0\cos(\omega(\Vect{k})t),
\end{equation}
and thus the exact solution for the particle velocity has the following form:
\begin{equation}\label{EXACT_VEL}
 v_{i,j}(t)=V^0\int_{\Vect{k}}
 \cos\bigl(\omega(\Vect{k})t-\Vect{k}\cdot\Vect{x}_{i,j}\bigr)\dd\Vect{k}.
\end{equation}
The form of the solution for the particle velocity~(\ref{EXACT_VEL}) implies that it is symmetric with respect to both main horizontal and main vertical axes of the lattice. Moreover, $v_{i,j}=v_{j,i}$ because the dispersion relation is symmetric with respect to the interchange~$k_1 \leftrightarrow k_2$, so the velocity field is also symmetric with respect to the main diagonal of the lattice.
\par In the next section, asymptotic analysis of Eq.~(\ref{EXACT_VEL}) is performed.

\section{Approximate solution}\label{SECT3}
We seek an approximate solution for the particle velocity~(\ref{EXACT_VEL}). For that, we follow the approach, history of which, to the best of our knowledge, starts from the works by L. I. Slepyan~\cite{Slepyan} and G. B. Whitham~\cite{Whitham}, dedicated to continuum wave problems. For the discrete ones this approach is used in conjunction with simultaneous continualization of the
lattice, starting from~\cite{Gavrilov2022}. We introduce a generalization of the approach to the scalar square lattice.
\par Put~$\Vect{x}_{i,j}=w\omega_\mathrm{e}t\Vect{e}$, $\Vect{e}\defeq(\cos \alpha\; \sin \alpha)^\top$,
where
\begin{equation}\label{W_ALPHA}
 w=\frac{\sqrt{i^2+j^2}}{\omega_\mathrm{e}t}, \quad \tan \alpha=\frac{j}{i}.
\end{equation}
\par \small \textit{Remark}~1. If the initial perturbation is applied at a site~$\Vect{x}^0 = (i_0\; j_0)^\top \neq \Vect{0}$, then~$w\omega_\mathrm{e}t = |\Vect{x}_{i,j} - \Vect{x}^0|$ and~$\Vect{e} = (\Vect{x}_{i,j} - \Vect{x}^0)/|\Vect{x}_{i,j} - \Vect{x}^0|$ (with~$\tan\alpha = (j-j_0)/(i-i_0)$). \\
\normalsize
We assume~$\alpha$ to vary continuously. Then, the exact solution for the particle velocity takes the form
\begin{equation}\label{eq:integral}
 v_{i,j}(t)=V^0\mathrm{Re}\,I,\qquad
 I\defeq\int_{\Vect{k}}e^{\ii\varphi(\Vect{k})\omega_\mathrm{e}t}
 \,\dd\Vect{k},\qquad
 \varphi(\Vect{k})\defeq\frac{1}{\omega_\mathrm{e}}\omega(\Vect{k})-w\Vect{e}\cdot\Vect{k}.
\end{equation}
Further, we consider the first octant~$0\leq\alpha\leq\frac{\pi}{4}$. The solution for the remaining octants is obtained by symmetrization with respect to the main diagonal and then with respect to the main vertical and horizontal axes.
\par To estimate the large-time asymptotics of~$I$, we use the stationary phase approximation~\cite{Fedoryuk}. The stationary point, $\Vect{\theta}$, satisfies the condition
\begin{equation}\label{COND_FOR_STATE}
\nabla_{\Vect{k}}\varphi(\Vect{k})|_{\Vect{k}=\Vect{\theta}}=\Vect{0},
\end{equation}
from which the following equation follows:
\begin{equation}\label{STAT_POINT_EQ}
\Vect{v}_g(\Vect{\theta})=w v_s \Vect{e},
\end{equation}
where~$\Vect{v}_g(\Vect{k})\defeq a\nabla_{\Vect{k}}\omega(\Vect{k})$ is the group velocity; $v_s\defeq \omega_\mathrm{e}a$ is the speed of sound; $a$ is the undeformed bond length. From~$|\Vect{v}_g|\leq v_s$ the domain for~$w$, which we take into account, follows:
\begin{equation*}
    0<w<1.
\end{equation*}
Consideration of the acoustic front~$w=1$ requires a separate long-wave treatment and lies beyond the scope of present paper. The condition~(\ref{STAT_POINT_EQ}) states that the dominant waves reaching an observation point moving at velocity~$w v_s \Vect{e}$ are the modes whose group velocity matches that observation velocity. Introduce also the Hessian matrix of the phase function at the stationary point:
\begin{equation}\label{HESSIAN_DEF}
\Vect{\mathcal H}(\Vect{\theta})\defeq \left(\nabla_{\Vect{k}} \otimes \nabla_{\Vect{k}}\right)\varphi(\Vect{k})|_{\Vect{k}=\Vect{\theta}},
\end{equation}
where~$\otimes$ stands for the dyadic product of vectors. In the next sections, we provide the asymptotic estimation of~$I$ for the cases depending on the determinant of~$\Vect{\mathcal{H}}$. Let a ray~$(w,\alpha)$ to be referred to as a~\emph{regular ray} when every stationary point,~$\boldsymbol{\theta}_s$, is nondegenerate, meaning~$\det\boldsymbol{\mathcal{H}}(\Vect{\theta}_s)\neq 0$.
A ray~$(w,\alpha)$ is called a \emph{singular ray} when at least one stationary point is degenerate, meaning~$\det\boldsymbol{\mathcal{H}}(\Vect{\theta}_s)=0$. 
\subsection{Asymptotics along regular rays}\label{SECT3_1}
\par For a regular ray the two-dimensional stationary-phase formula of Fedoryuk~\cite{Fedoryuk} applied to the integral in Eq.~\eqref{eq:integral} yields the leading large-time behavior of~$I$ as~$\omega_\mathrm{e}t\to\infty$:
\begin{equation}\label{eq:stat_phase_I}
 I \sim \frac{1}{2\pi\omega_\mathrm{e}t}\sum_s
 \frac{1}{\sqrt{|\det\boldsymbol{\mathcal{H}}(\Vect{\theta}_s)|}}
 \exp\!\left[\ii\left(\varphi(\boldsymbol{\theta}_s) \omega_\mathrm{e}t+ \frac{\pi}{4}\sgn\boldsymbol{\mathcal{H}}(\Vect{\theta}_s)\right)\right],
\end{equation}
where~$\sim$ stands for the sign of the large-time asymptotically equivalent function. Here~$\sgn\boldsymbol{\mathcal{H}}(\Vect{\theta}_s)$ is signature of the Hessian matrix~(the difference between the number of positive and negative eigenvalues).
Let~$\displaystyle \kappa\defeq \frac{\omega(\Vect{\theta})^2}{4\omega_\mathrm{e}^2}$. Taking into account~$\kappa \neq 1$~(for regular rays), rewriting of Eq.~(\ref{STAT_POINT_EQ}) results in the following equation:
\begin{equation}\label{eq:cubic_Q}
 \underbrace{\kappa^3 + 2(w^2-2)\kappa^2 + \bigl(w^4\cos^2 2\alpha - 4w^2 + 5\bigr)\kappa + 2(w^2-1)}_{\displaystyle Q(\kappa)} = 0,
\end{equation}
which admits the factored form
\begin{equation}\label{eq:cubic_Q_short}
 Q(\kappa) = (\kappa-2+2w^2)(\kappa-1)^2 + w^4\kappa\cos^22\alpha = 0,
 \quad
 Q'(\kappa) = (\kappa-1)^2 + 2(\kappa-1)(\kappa-2+2w^2) + w^4\cos^22\alpha.
\end{equation}
Note that Eq.~\eqref{eq:cubic_Q} coincides with Eq.~(75) of~\cite{KuzkinKrivtsov} in accordance to the notation used there. For the first octant, the stationary points are expressed as 
\begin{equation}\label{eq:theta_recovery}
\Vect{\theta}_s(w,\alpha)=(\theta_s^+\;\theta_s^-)^\top,\quad  \theta_s^\pm\defeq \arccos\!\left(1 - \kappa_s \pm \frac{\kappa_s w^2\cos 2\alpha}{\kappa_s-1}\right),
\end{equation}
where~$\theta_s^+$ and~$\theta_s^-$ are related to the first and second components of~$\Vect{\theta}_s$ respectively. The Hessian at the stationary point can be expressed from~$Q$ as
\begin{equation}\label{eq:detH_Qp}
 \det\boldsymbol{\mathcal{H}}(\Vect{\theta}_s) = \frac{Q'(\kappa_s)}{8(\kappa_s - 1)}.
\end{equation}
Therefore, off the diagonal, a stationary point is degenerate ($\det\boldsymbol{\mathcal{H}}(\Vect{\theta}_s)=0$) if and only if~$\kappa_s$ is a multiple root of~$Q(\kappa)=0$. The roots are found by the transformation of~$Q(\kappa)$ to the depressed cubic one and using the Cardano formula. \par
\begin{figure}[h!]
    \centering
    \includegraphics[width=0.55\textwidth]{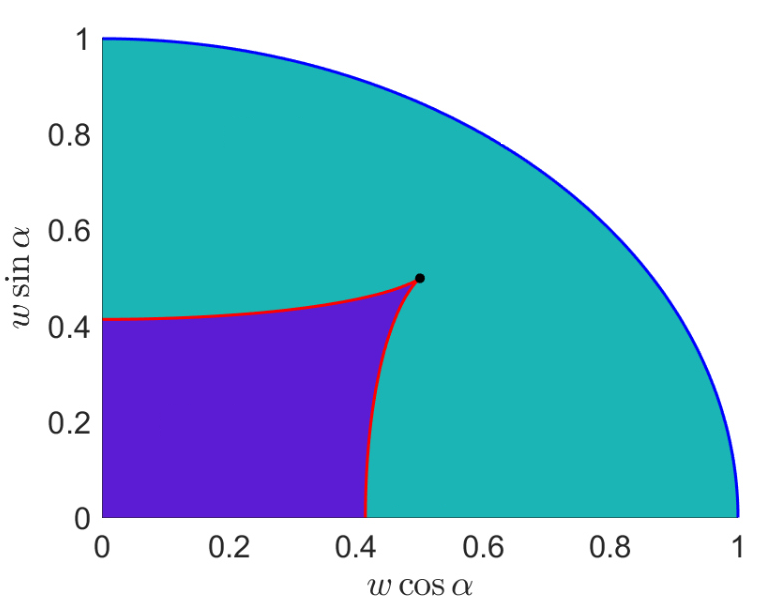}
    \caption{Distribution of the stationary points. The red line and blue lines correspond to the inner~\mbox{$\mathcal{D}=0$} and acoustic~$w=1$ fronts~(including black point, corresponding to the corner of the inner front) respectively.}
    \label{fig2}
\end{figure}

 Introduce
\begin{equation}\label{DISCRIMINANT}
\mathcal{D}\defeq \left[\left(\frac{2-w^2}{3}\right)w^4\cos^22\alpha-\frac{(1-2w^2)^3}{27}\right]^2+\frac{1}{27}\left[w^4\cos^22\alpha-\frac{(1-2w^2)^2}{3}\right]^3.
\end{equation}
The sign of~$\mathcal{D}$ determines the number of real stationary points: three real roots exist for~$\mathcal{D}<0$~(behind inner front), two roots coalesce on~$\mathcal{D}=0$ (the inner front), and a single real root exists for~$\mathcal{D}>0$~(between the inner and acoustic fronts, see Fig.\ref{fig2}).
\par In the case of three real roots, these can be shown to satisfy the following inequality:
\begin{equation}\label{eq:root_order}
 0 < \kappa_1 < 1 < \kappa_2 < \kappa_3 < 2-2w^2,
\end{equation}
where
\begin{equation}\label{KAPPA_THREE_R}
\kappa_s(w,\alpha)=\frac{4-2w^2}{3}+\frac{2}{3}\sqrt{(1-2w^2)^2-3w^4\cos^22\alpha}\,\cos \psi_s,
\end{equation}
\begin{equation}\label{PSI_S}
\psi_s(w,\alpha)\defeq\frac{1}{3} \left(\arccos \left(\frac{ (1-2w^2)^3-\left(18 -9w^2\right)w^4\cos^22\alpha }{((1-2w^2)^2-3w^4\cos^22\alpha)^{3/2}}\right)-2\pi(3-s)\right).
\end{equation}
Therefore, from~\eqref{eq:detH_Qp} it follows that$~\det\boldsymbol{\mathcal{H}}_1<0$~(saddle), $\det\boldsymbol{\mathcal{H}}_2<0$ (saddle), and~\mbox{$\det\boldsymbol{\mathcal{H}}_3>0$}~(extremum). Each saddle has one positive and one negative eigenvalue, therefore~$\sigma_1=0$ and~$\sigma_2=0$. For~$s=3$, the inequality~$\kappa_3>1$ implies~$\tr\boldsymbol{\mathcal{H}}(\Vect{\theta}_3) = (2-2\kappa_3-w^2)/(2\sqrt{\kappa_3}) < 0$; both eigenvalues are negative (local maximum of the phase), giving~$\sigma_3=-2$. The expression for the particle velocity has the form
\begin{equation}\label{eq:VEL_THREE}
v_{w\omega_\mathrm{e}t\cos \alpha, \,w\omega_\mathrm{e}t\sin \alpha}(t)\vert_{\mathcal{D}<0}\simeq\frac{V^0(1-H(\mathcal{D}))}{\pi\omega_\mathrm{e}t}\Bigl(\mathcal{A}_1\cos\left( \mathcal{W}_1t\right)+\mathcal{A}_2\cos\left( \mathcal{W}_2t\right)+\mathcal{A}_3\sin\left( \mathcal{W}_3t\right)\Bigr),   
\end{equation}
\begin{equation}\label{eq:W_CHAR}
\mathcal{W}_{s}(w,\alpha)\defeq \omega \left(\Vect{\theta}_s \right) - w\omega_\mathrm{e}\bigl(\theta_s^+(w,\alpha)\cos\alpha + \theta_s^-(w,\alpha)\sin\alpha\bigr),
\end{equation}
\begin{equation}\label{eq:V_AMP_3}
 \mathcal{A}_s(w,\alpha)\defeq
 \sqrt{\frac{6|\kappa_s-1|}{((1-2w^2)^2-3w^4\cos^22\alpha)\vert4\cos^2\psi_s-1 \vert}},
\end{equation}
where~$H$ is the Heaviside function. \par In the case of one real root $\det\boldsymbol{\mathcal{H}}(\Vect{\theta}_1)<0$, therefore, the stationary point is a saddle with signature~$\sigma_1=0$. The expression for the particle velocity has the form
\begin{equation}\label{eq:VEL_ONE}
v_{w\omega_\mathrm{e}t\cos \alpha, \,w\omega_\mathrm{e}t\sin \alpha}(t)\vert_{\mathcal{D}>0}\simeq \frac{V^0H(\min(\mathcal{D},1-w))}{\pi \omega_\mathrm{e}t}\sqrt{\frac{6\bigl|\kappa_1-1\bigr|}{\left(2w^2+3\kappa_1-4\right)^2+3w^4\cos^22\alpha-(1-2w^2)^2}}\cos \left(\mathcal{W}_1t\right),
\end{equation}
\begin{equation}\label{KAPPA_ONE_R}
\small\kappa_1(w,\alpha)=\frac{4-2w^2}{3}+\sqrt[3]{\frac{(1-2w^2)^3}{27}-\frac{2-w^2}{3}w^4\cos^22\alpha + \sqrt{\mathcal{D}}}
 + \sqrt[3]{\frac{(1-2w^2)^3}{27}-\frac{2-w^2}{3}w^4\cos^22\alpha - \sqrt{\mathcal{D}}}.
\end{equation}
The singular case~$\mathcal{D}=0$ ($0\le\alpha<\pi/4$), together with the diagonal corner~$w=1/\sqrt{2}$ where the Hessian is degenerate, is considered in the next subsection.

\subsection{Asymptotics on the inner front}\label{SECT3_2}

When two or more stationary points coalesce on the inner front, $\det\boldsymbol{\mathcal{H}}=0$ and the regular stationary-phase approximation~\eqref{eq:stat_phase_I} diverges. Theory of asymptotic analysis of the Fourier-type integrals for the degenerate case is presented in~\cite{Fedoryuk, Wong}. Below we propose a clear asymptotic analysis of the degenerate case of~$I$ in Eq.~(\ref{eq:integral}).
\par In the Arnold classification of singularities of differentiable maps~\cite{Arnold,ArnoldGZV}, the smooth points of the inner front correspond to fold~($\mathrm{A}_2$) singularities where two stationary points merge, while the four diagonal corners correspond to cusp~($\mathrm{A}_3$) singularities where all three stationary points merge.
\par At any singular point~$\Vect{\theta}_\mathrm{f}$ on the inner front, one eigenvalue of the symmetric Hessian~$\boldsymbol{\mathcal{H}}$ vanishes, while the other equals the trace~$\lambda\defeq\tr\boldsymbol{\mathcal{H}}<0$.
We introduce the orthonormal eigenbasis~$(\Vect{p},\Vect{p}_\perp)$ defined by
\begin{equation}\label{eq:eigenbasis_def}
 \boldsymbol{\mathcal{H}}\Vect{p} = \mathbf{0},
 \qquad
 \boldsymbol{\mathcal{H}}\Vect{p}_\perp = \lambda\Vect{p}_\perp,
 \qquad
 |\Vect{p}| = |\Vect{p}_\perp| = 1
\end{equation}
and expand~$\varphi$ around~$\Vect{\theta}_\mathrm{f}$ in local coordinates~$(\xi,\zeta)$ along this basis:
\begin{equation}\label{eq:local_k_phase}
 \Delta\varphi(\xi,\zeta)\defeq\varphi(\Vect{\theta}_\mathrm{f} + \xi\Vect{p} + \zeta\Vect{p}_\perp) - \varphi(\Vect{\theta}_\mathrm{f}),
\end{equation}
where~subscripts~$\xi$ and~$\zeta$ denote partial derivatives of the shifted phase function~$\Delta\varphi(\xi,\zeta)$.
At the origin~$\xi=\zeta=0$, the stationarity and eigenbasis conditions give~$\Delta\varphi_\xi = \Delta\varphi_\zeta = \Delta\varphi_{\xi\xi} = \Delta\varphi_{\xi\zeta} = 0$ and~$\Delta\varphi_{\zeta\zeta} = \lambda\neq 0$.
Define the higher-order phase derivatives at~$(0,0)$:
\begin{equation}\label{eq:phase_deriv_defs}
 \chi_3\defeq\Delta\varphi_{\xi\xi\xi}(0,0),
 \qquad
 \mu_3\defeq\Delta\varphi_{\xi\xi\zeta}(0,0),
 \qquad
 \chi_4\defeq\Delta\varphi_{\xi\xi\xi\xi}(0,0).
\end{equation}
Therefore, the Taylor expansion of the phase function reads
\begin{equation}\label{eq:phase_taylor}
 \Delta\varphi(\xi,\zeta) = \frac{\lambda}{2}\zeta^2 + \frac{\chi_3}{6}\xi^3 + \frac{\mu_3}{2}\xi^2\zeta + \frac{\chi_4}{24}\xi^4 + \cdots,
\end{equation}
where omitted terms are cubic or higher in~$\zeta$ or of weighted order exceeding~$\xi^4$.
We eliminate the nondegenerate transverse variable~$\zeta$ from the transverse stationarity condition~$\Delta\varphi_\zeta(\xi,\zeta)=0$ for~$\zeta=\mathcal{F}(\xi)$ near~$\xi=0$, which yields~$\mathcal{F}'(0)=0$ and
\begin{equation}\label{eq:LS_curve}
 \mathcal{F}(\xi) = -\frac{\mu_3}{2\lambda}\xi^2 + O(\xi^3).
\end{equation}
Substituting~$\zeta=\mathcal{F}(\xi)$ to Eq.~\eqref{eq:phase_taylor} produces the one-dimensional reduced phase~\mbox{$\Delta\Tilde{\varphi}(\xi)\defeq\Delta\varphi(\xi,\mathcal{F}(\xi))$}:
\begin{equation}\label{eq:reduced_phase}
 \Delta\Tilde{\varphi}(\xi) = \frac{\chi_3}{6}\xi^3 + \mu_4\xi^4 + O(\xi^5),
\end{equation}
\begin{equation}\label{MU4}
  \mu_4\defeq\frac{\chi_4}{24} - \frac{\mu_3^2}{8\lambda}.  
\end{equation}
At~$\omega_\mathrm{e}t \rightarrow \infty$, rapid oscillations localize the singular contribution~$I$ of Eq.~\eqref{eq:integral} to a small neighborhood of~$\Vect{\theta}_\mathrm{f}$.
Since~$(\mathbf{p},\mathbf{p}_\perp)$ is orthonormal, the coordinate change~$\Vect{k} = \Vect{\theta}_\mathrm{f} + \xi\mathbf{p} + \zeta\mathbf{p}_\perp$ corresponds to unit Jacobian.
Introducing the shifted transverse coordinate~$\widetilde{\zeta} \defeq \zeta - \mathcal{F}(\xi)$ (also of unit Jacobian) and expanding the phase around~$\widetilde{\zeta}=0$ at fixed~$\xi$, the linear term in~$\widetilde{\zeta}$ vanishes identically by the transverse stationarity condition~$\Delta\varphi_\zeta = 0$.
Replacing~$\Delta\varphi_{\zeta\zeta} = \lambda + O(\xi)$ by the constant~$\lambda$ to leading order decouples~$\xi$ and~$\widetilde{\zeta}$ in the exponent, so the double integral factors into a product of two one-dimensional integrals:
\begin{equation}\label{INT_DECOUPLING}
 I \sim \frac{e^{\ii \varphi(\Vect{\theta}_\mathrm{f})\omega_\mathrm{e}t}}{4\pi^2}
 \left(\int_{-\varepsilon}^{\varepsilon} e^{\ii\omega_\mathrm{e}t\,\Delta\Tilde{\varphi}(\xi)}\,\dd\xi\right)
 \left(\int_{-\varepsilon}^{\varepsilon} e^{\frac{\ii}{2}\omega_\mathrm{e}t\,\lambda\,\widetilde{\zeta}^2}\,\dd\widetilde{\zeta}\right).
\end{equation}
As~$\omega_\mathrm{e}t\to\infty$, the oscillatory <<tails>> outside~$[-\varepsilon; \varepsilon]$ contain no stationary points and are asymptotically negligible, allowing both integration limits to be extended to~$\mathbb{R}$.
Evaluating the resulting Fresnel-type integral, where~$\lambda<0$ supplies the phase factor~$e^{-\ii\pi/4}$, reduces~$I$ to the one-dimensional integral
\begin{equation}\label{eq:I_reduced_1D}
 I \sim \frac{e^{\ii \left(\varphi(\Vect{\theta}_\mathrm{f})\omega_\mathrm{e}t -\pi/4\right)}}{2\pi^{3/2}}
 \sqrt{\frac{1}{2|\lambda|\omega_\mathrm{e}t}}
 \int_{\mathbb{R}} e^{\ii\omega_\mathrm{e}t\,\Delta\Tilde{\varphi}(\xi)}\,\dd\xi.
\end{equation}
On the smooth fold branch, $\chi_3\neq 0$ and the cubic term~$\frac{1}{6}\chi_3\xi^3$ governs the integral ($A_2$ singularity).
At the diagonal corner, $\chi_3=0$ and~$\chi_4=0$, while~$\mu_3\neq 0$; the quadratic transverse drift~$\mathcal{F}(\xi)$ in Eq.~\eqref{eq:LS_curve} results in the entire effective quartic coefficient~$\mu_4 = -\mu_3^2/(8\lambda)>0$, producing the~$A_3$ cusp singularity.
\par Along the inner front off the diagonal, the coalescence of two roots satisfies~$Q(\kappa_\mathrm{f})=0$ and~$Q'(\kappa_\mathrm{f})=0$, where~$\kappa_\mathrm{f}=\omega(\Vect{\theta}_\mathrm{f})^2/(4\omega_\mathrm{e}^2)$. Therefore, geometric locus of the inner front satisfies equation
\begin{equation}\label{eq:kQp_minus_Q}
 (\kappa_\mathrm{f}-1)\bigl(\kappa_\mathrm{f}^2 - (1-w^2)(\kappa_\mathrm{f}+1)\bigr) = 0.
\end{equation}
Since~$\kappa_\mathrm{f}>1$ on the smooth fold branch (extending continuously to~$\kappa_\mathrm{f}=1$ at the cusp), for~$\kappa_\mathrm{f}\in[1;\sqrt{2}]$:
\begin{equation}\label{eq:inner_front_implicit}
 w_\mathrm{f}^2 = 1 - \frac{\kappa_\mathrm{f}^2}{\kappa_\mathrm{f} + 1},
 \qquad
 w_\mathrm{f}^4 \cos^2 \alpha \sin^2\alpha = \frac{2 - \kappa_\mathrm{f}^2}{4(\kappa_\mathrm{f} + 1)^2}
\end{equation}
and thus 
\begin{equation}\label{eq:kappa_f_of_alpha}
\frac{(\kappa_\mathrm{f}-1)^{3/2}(\kappa_\mathrm{f}+1)^{1/2}}{1+\kappa_\mathrm{f} - \kappa_\mathrm{f}^2}=\cos 2\alpha.
\end{equation}
For any given $\alpha\in[0;\pi/4]$, Eq.~\eqref{eq:kappa_f_of_alpha} has a unique root~$\kappa_\mathrm{f}\in[1;\sqrt{2}]$.
\par \small \textit{Remark}~$2$.
The curve~\eqref{eq:inner_front_implicit} coincides with Eq.~(75) of~\cite{KuzkinKrivtsov} in accordance to the notation used there.\\
\normalsize Further, we derive the asymptotic approximation for the velocity near the inner front.
\subsubsection{Asymptotics near smooth fold}\label{SECT3_2_1}
Consider a velocity in a narrow neighborhood of a smooth fold point~$\Vect{w}_\mathrm{f}(\kappa_\mathrm{f})\defeq w_\mathrm{f}\Vect{e}$. 
Introduce the parameter~$\epsilon$, defining deviation from the front along a vector~$\Vect{p}(\kappa_\mathrm{f})$:
\begin{equation}\label{VECT_P_KF}
\Vect{p}(\kappa_\mathrm{f})=-\frac{1}{\sqrt{\mathcal{C}_1^2\sin^2\alpha_\mathrm{f}+\mathcal{C}_2^2\cos^2\alpha_\mathrm{f}}}\begin{pmatrix}\mathcal{C}_2\cos\alpha_\mathrm{f}\\ \mathcal{C}_1\sin\alpha_\mathrm{f} \end{pmatrix},\quad  \mathcal{C}_{1,2}=1-\kappa_\mathrm{f}\left(1\mp\sqrt{\frac{\kappa_\mathrm{f} -1}{\kappa_\mathrm{f} +1}}\right),
\end{equation}
where~$\alpha_\mathrm{f}$ is the ray angle of the front point~$\Vect{w}_\mathrm{f}(\kappa_\mathrm{f})$ given by Eq.~\eqref{eq:kappa_f_of_alpha}. Here~$\Vect{p}(\kappa_\mathrm{f})$  is the unit normal to the inner front curve~$\Vect{w}_\mathrm{f}(\kappa_\mathrm{f})$, oriented outward toward the domain ahead of the inner front. Then, any observation velocity~$\Vect{w}= w\Vect{e}$ in a narrow neighborhood of the smooth fold is represented as
\begin{equation}\label{W_INNER_NEIGH}
 \Vect{w} = \Vect{w}_\mathrm{f}(\kappa_\mathrm{f}) + \epsilon\,\Vect{p}(\kappa_\mathrm{f}), 
\end{equation}
where, for a given~$\Vect{w}$, the parameter~$\kappa_\mathrm{f}$ satisfies the condition~$\Vect{p}_\perp(\kappa_\mathrm{f})\cdot\bigl(\Vect{w} - \Vect{w}_\mathrm{f}(\kappa_\mathrm{f})\bigr) = 0$ and~$\epsilon = \Vect{p}(\kappa_\mathrm{f})\cdot\bigl(\Vect{w} - \Vect{w}_\mathrm{f}(\kappa_\mathrm{f})\bigr)$, with
\begin{equation}\label{VECT_P_RERP}
 \Vect{p}_\perp(\kappa_\mathrm{f}) = \frac{1}{\sqrt{\mathcal{C}_1^2\sin^2\alpha_\mathrm{f}+\mathcal{C}_2^2\cos^2\alpha_\mathrm{f}}}
 \begin{pmatrix}\mathcal{C}_1\sin\alpha_\mathrm{f} \\ -\mathcal{C}_2\cos\alpha_\mathrm{f}\end{pmatrix}.
\end{equation}
Adding~$-\epsilon\,\Vect{p}\cdot\Vect{\theta}_\mathrm{f} - \epsilon\xi$ to the local phase~$\Delta\varphi$ leaves the transverse stationarity condition~$\Delta\varphi_\zeta=0$ unchanged and modifies the reduced phase~\eqref{eq:reduced_phase} to~$\Psi_\mathrm{f} + \frac{1}{6}\chi_3\xi^3 - \epsilon\xi + O(\xi^4)$, where
\begin{equation}\label{PSI_F}
 \Psi_\mathrm{f}\defeq 2\sqrt{\kappa_\mathrm{f}} - \bigl(\Vect{w}_\mathrm{f} + \epsilon\,\Vect{p}(\kappa_\mathrm{f})\bigr)\cdot\Vect{\theta}_\mathrm{f}.
\end{equation}
Define the fold length scale~$\mathcal{L}_\mathrm{f}(\kappa_\mathrm{f})$ and the scaled normal coordinate~$\mathcal{Z}$:
\begin{equation}\label{eq:Lf_Z_def}
 \mathcal{L}_\mathrm{f}(\kappa_\mathrm{f})\defeq \frac{2^{2/3}\sqrt{\kappa_\mathrm{f}^2 + \kappa_\mathrm{f} - 1}}{\kappa_\mathrm{f}^{1/3}(\kappa_\mathrm{f}+2)^{1/3}(\kappa_\mathrm{f}-1)^{1/6}},
 \qquad
 \mathcal{Z}\defeq \mathcal{L}_\mathrm{f}(\kappa_\mathrm{f})\,\epsilon\,(\omega_\mathrm{e}t)^{2/3}.
\end{equation}
Since~$\chi_3=-\frac{\kappa_\mathrm{f}(\kappa_\mathrm{f}+2)\sqrt{\kappa_\mathrm{f}-1}}{2(\kappa_\mathrm{f}^2 + \kappa_\mathrm{f} - 1)^{3/2}}<0$, the change of variable~$\xi = -\mathcal{L}_\mathrm{f}(\kappa_\mathrm{f})(\omega_\mathrm{e}t)^{-1/3}\,\tau$ transforms the cubic exponent to~$\omega_\mathrm{e}t\bigl(\frac{1}{6}\chi_3\xi^3-\epsilon\xi\bigr) = \frac{1}{3}\tau^3 + \mathcal{Z}\tau$.
Using the Airy integral representation
\begin{equation}\label{eq:Airy_def}
 \Ai(\mathcal{Z}) \defeq \frac{1}{2\pi}\int_{\mathbb{R}} e^{\ii(\tau^3/3 + \mathcal{Z}\tau)}\,\dd\tau
\end{equation}
in Eq.~\eqref{eq:I_reduced_1D} results in the leading term of the integral~$I$ near the smooth fold:
\begin{equation}\label{eq:Airy_profile_I}
 I \sim \frac{\Ai(\mathcal{Z})\mathcal{L}_\mathrm{f}(\kappa_\mathrm{f})}{\sqrt{2\pi|\lambda(\kappa_\mathrm{f})| }(\omega_\mathrm{e}t)^{5/6}} e^{\ii(\mathcal{W}_\mathrm{f}t - \pi/4)},\quad \lambda(\kappa_\mathrm{f})=-\frac{\kappa_\mathrm{f}^2 + \kappa_\mathrm{f} - 1}{2\sqrt{\kappa_\mathrm{f}}(\kappa_\mathrm{f}+1)},\quad \mathcal{W}_\mathrm{f}\defeq \Psi_\mathrm{f}\omega_\mathrm{e},
\end{equation}
and therefore,
\begin{equation}\label{eq:Airy_profile_v}
v_{w\omega_\mathrm{e}t\cos \alpha, \,w\omega_\mathrm{e}t\sin \alpha}(t)\vert_{|\epsilon|\ll 1} \simeq 
\frac{V^0\Ai(\mathcal{Z})2^{2/3}\sqrt{\kappa_\mathrm{f}+1}}{\sqrt{\pi}\kappa_\mathrm{f}^{1/12}(\kappa_\mathrm{f}+2)^{1/3}(\kappa_\mathrm{f}-1)^{1/6}(\omega_\mathrm{e}t)^{5/6}}\cos\!\left(\mathcal{W}_\mathrm{f}t - \frac{\pi}{4}\right).
\end{equation}
The smooth fold acts as a wave caustic where two short-wave modes merge and cease to propagate into the outer region.
Dispersion of the lattice regularizes the caustic into a diffraction boundary layer of velocity width~$\epsilon = O((\omega_\mathrm{e}t)^{-2/3})$, which spreads slowly across~$O((\omega_\mathrm{e}t)^{1/3})$ lattice sites.
On the illuminated interior side of the front ($\epsilon<0$), the two real wave groups associated with~$\kappa_2$ and~$\kappa_3$ arrive with nearly matching group velocities and interfere, producing the oscillatory fringes of~$\Ai(Z)$.
Across the front into the shadow side ($\epsilon>0$), this coalescing pair becomes evanescent and decays exponentially into a smooth diffraction tail.
The shadow region, nevertheless, remains populated by the third, nondegenerate wave mode (corresponding to the saddle point~$\kappa_1 = 2/(\kappa_\mathrm{f}+1)$ on the front), which propagates independently as a regular~$O((\omega_\mathrm{e}t)^{-1})$ described by Eq.~\eqref{eq:stat_phase_I}~(the corresponding term is not taken into account in~\eqref{eq:Airy_profile_v}). For~$\epsilon=0$ we have
\begin{equation}\label{VEL_FOLD}
v_{w_\mathrm{f}\omega_\mathrm{e}t\cos \alpha, \,w_\mathrm{f}\omega_\mathrm{e}t\sin \alpha}(t) \simeq 
\frac{V^02^{2/3}\sqrt{\kappa_\mathrm{f}+1}}{3^{2/3}\Gamma(2/3)\sqrt{\pi}\kappa_\mathrm{f}^{1/12}(\kappa_\mathrm{f}+2)^{1/3}(\kappa_\mathrm{f}-1)^{1/6}(\omega_\mathrm{e}t)^{5/6}}\cos\!\left(\mathcal{W}_\mathrm{f}\vert_{\epsilon=0}t - \frac{\pi}{4}\right).
\end{equation}
In particular, at the intersection with the main horizontal axis~($w=\sqrt{2}-1, \alpha=0$), we obtain
\begin{equation}\label{VEL_FOLD_HORIZ}
 v_{(\sqrt{2}-1)\omega_\mathrm{e}t,0}(t)
 \simeq 
 \frac{V^0 2^{11/24}(\sqrt{2}+1)^{1/3}}{3^{2/3}\Gamma(2/3)\sqrt{\pi}(\omega_\mathrm{e}t)^{5/6}}
 \cos\!\left(\left(2^{5/4}-(\sqrt{2}-1)\arccos \left(3-2\sqrt{2} \right)\right)\omega_\mathrm{e}t - \frac{\pi}{4}\right).
\end{equation}
\subsubsection{Asymptotics near the cusp}\label{SECT3_2_2}
Consider a velocity in a narrow neighborhood of the cusp~$(w=\sqrt{2}/2,\, \alpha=\pi/4)$. 
At the diagonal corner~($\kappa_\mathrm{f}=1$)~$\lambda=-1/4$ and~the parameters of phase decomposition at~$\Vect{\theta}_\mathrm{c}=(\pi/2 \;\;\pi/2)^\top$, defined by Eqs.~\eqref{eq:phase_deriv_defs} and~\eqref{MU4} are as follows:
\begin{equation}\label{eq:cusp_params_3}
 \chi_{3} = 0,
 \qquad
 \mu_{3} = -\frac{1}{2\sqrt{2}},
 \qquad
 \chi_{4} = 0,
 \qquad
 \mu_{4}=\frac{1}{16}.
\end{equation}
Introduce local observation-velocity offsets~$(\epsilon_\perp,\epsilon_\parallel)$ along the cusp eigenbasis~$(\Vect{p},\Vect{p}_\perp)$, where~$\Vect{p}=(\sqrt{2}/2\;\; -\sqrt{2}/2)^\top$, $\Vect{p}_\perp=(\sqrt{2}/2\;\; \sqrt{2}/2)^\top$. Then, the geometric locus of the points in the neighborhood of the cusp can be represented as
\begin{equation}\label{eq:cusp_coords}
 \Vect{w} = \epsilon_\perp\Vect{p} + \left(\frac{\sqrt{2}}{2} + \epsilon_\parallel\right)\Vect{p}_\perp.
\end{equation}
The perturbed phase near~$\Vect{\theta}_\mathrm{c}$ expands as
\begin{equation}\label{eq:cusp_phase_2D}
 \varphi(\boldsymbol{\theta}_\mathrm{c} + \xi\Vect{p} + \zeta\Vect{p}_\perp)
 = 2 - \frac{\pi}{2} - \frac{\pi}{\sqrt{2}}\epsilon_\parallel
 - \frac{1}{8}\zeta^2 + \left(-\frac{1}{4\sqrt{2}}\xi^2 - \epsilon_\parallel\right)\zeta
 - \epsilon_\perp\xi + O(\zeta^3)+O( \xi^2\zeta^2)+O(\xi^4\zeta).
\end{equation}
Applying the transverse stationarity condition~($\varphi_\zeta = 0$) yields
\begin{equation}\label{eq:cusp_LS_shifted}
\zeta
 = -4\epsilon_\parallel - \frac{\xi^2}{\sqrt{2}} + O(\epsilon_\parallel^2)+O(\epsilon_\parallel\xi^2)+O(\xi^4).
\end{equation}
Substituting Eq.~\eqref{eq:cusp_LS_shifted} back into Eq.~\eqref{eq:cusp_phase_2D} eliminates~$\zeta$ and produces the reduced cusp phase
\begin{equation}\label{eq:cusp_phase_red}
 \Delta\varphi_{\mathrm{c}}(\xi)
 = \Psi_\mathrm{c} - \epsilon_\perp\xi + \frac{\epsilon_\parallel}{\sqrt{2}}\xi^2 + \frac{\xi^4}{16}
 + O(\epsilon_\parallel^3) + O(\epsilon_\parallel^2\xi^2) + O(\epsilon_\parallel\xi^4) + O(\xi^6),
 \qquad
 \Psi_\mathrm{c}\defeq 2 - \frac{\pi}{2} - \frac{\pi}{\sqrt{2}}\epsilon_\parallel + 2\epsilon_\parallel^2.
\end{equation}
Changing variable~$\xi = \sqrt{2}\,(\omega_\mathrm{e}t)^{-1/4}\tau$ so that~$\omega_\mathrm{e}t\,\xi^4/16 = \tau^4/4$, and introducing the Pearcey integral and scaled cusp coordinates
\begin{equation}\label{eq:Pearcey_def}
 \mathcal{P}(X,Y)\defeq \int_{\mathbb{R}} e^{\ii(\tau^4/4 + X\tau^2/2 + Y\tau)}\,\dd\tau,
 \qquad
 X\defeq 2\sqrt{2}\,\epsilon_\parallel(\omega_\mathrm{e}t)^{1/2},
 \qquad
 Y\defeq -\sqrt{2}\,\epsilon_\perp(\omega_\mathrm{e}t)^{3/4},
\end{equation}
we replace~$\varphi(\Vect{\theta}_\mathrm{f})$ by~$\Psi_\mathrm{c}$ and~$\Delta\Tilde{\varphi}(\xi)$ by~$\Delta\varphi_{\mathrm{c}}(\xi)-\Psi_\mathrm{c}$ in Eq.~\eqref{eq:I_reduced_1D}, which yields
\begin{equation}\label{eq:Pearcey_profile}
 I \sim \frac{1}{\pi^{3/2}(\omega_\mathrm{e}t)^{3/4}}
 e^{\ii(\mathcal{W}_\mathrm{c}t - \pi/4)}\mathcal{P}(X,Y),
 \qquad
 \mathcal{W}_\mathrm{c}\defeq \Psi_\mathrm{c}\omega_\mathrm{e},
\end{equation}
and, therefore,
\begin{equation}\label{VEL_NEAR_CUSP}
v_{w\omega_\mathrm{e}t\cos \alpha, \,w\omega_\mathrm{e}t\sin \alpha}(t)\vert_{|\epsilon_\perp| \ll 1, \,|\epsilon_\parallel| \ll 1}\simeq\frac{V^0\vert\mathcal{P}\left(2\sqrt{2}\,\epsilon_\parallel(\omega_\mathrm{e}t)^{1/2},-\sqrt{2}\,\epsilon_\perp(\omega_\mathrm{e}t)^{3/4}\right)\vert}{\pi^{3/2}(\omega_\mathrm{e}t)^{3/4}}\cos\left(\mathcal{W}_\mathrm{c}t-\frac{\pi}{4}+\arg \mathcal{P}\right).
\end{equation}
The diagonal corner acts as a focal tip where two smooth fold caustics meet and all three wave groups inside the inner front coalesce simultaneously.
The Pearcey integral~$\mathcal{P}(X,Y)$ captures the entire two-dimensional diffraction pattern around this focus, describing three-wave interference inside the cusp, smooth matching to Airy fringes along its two fold branches, and the transition to a single propagating wave outside.
This focal region is strongly elongated along the diagonal: its velocity scales~$\epsilon_\perp = O((\omega_\mathrm{e}t)^{-3/4})$ and~$\epsilon_\parallel = O((\omega_\mathrm{e}t)^{-1/2})$ correspond to a narrow diffraction spot spanning~$O((\omega_\mathrm{e}t)^{1/4})$ lattice sites across the diagonal and~$O((\omega_\mathrm{e}t)^{1/2})$ sites along it.
\par At the cusp~($\epsilon_\parallel=\epsilon_\perp=0$) we have~$\mathcal{P}(0,0)=\frac{\Gamma\left(1/4\right)}{\sqrt{2}}e^\frac{\mathrm{i}\pi}{8}$, and the expression for the velocity has the form
\begin{equation}\label{V_CUSP}
v_{\omega_\mathrm{e}t/2,\,\omega_\mathrm{e}t/2}(t)\simeq \frac{V^0\Gamma(1/4)}{\sqrt{2}\,\pi^{3/2}(\omega_\mathrm{e}t)^{3/4}}\cos\!\left(\left(2 - \frac{\pi}{2}\right)\omega_\mathrm{e}t - \frac{\pi}{8}\right).
\end{equation}
Thus, the approximated solution for the particle velocity is obtained. To return the field to discrete form, we make a reverse substitution to Eq.~(\ref{W_ALPHA}).
\section{Results}\label{SECT4}
\begin{figure}[h!]
\begin{minipage}[h!]{0.5\linewidth}
\center{\includegraphics[width=1.0\linewidth]{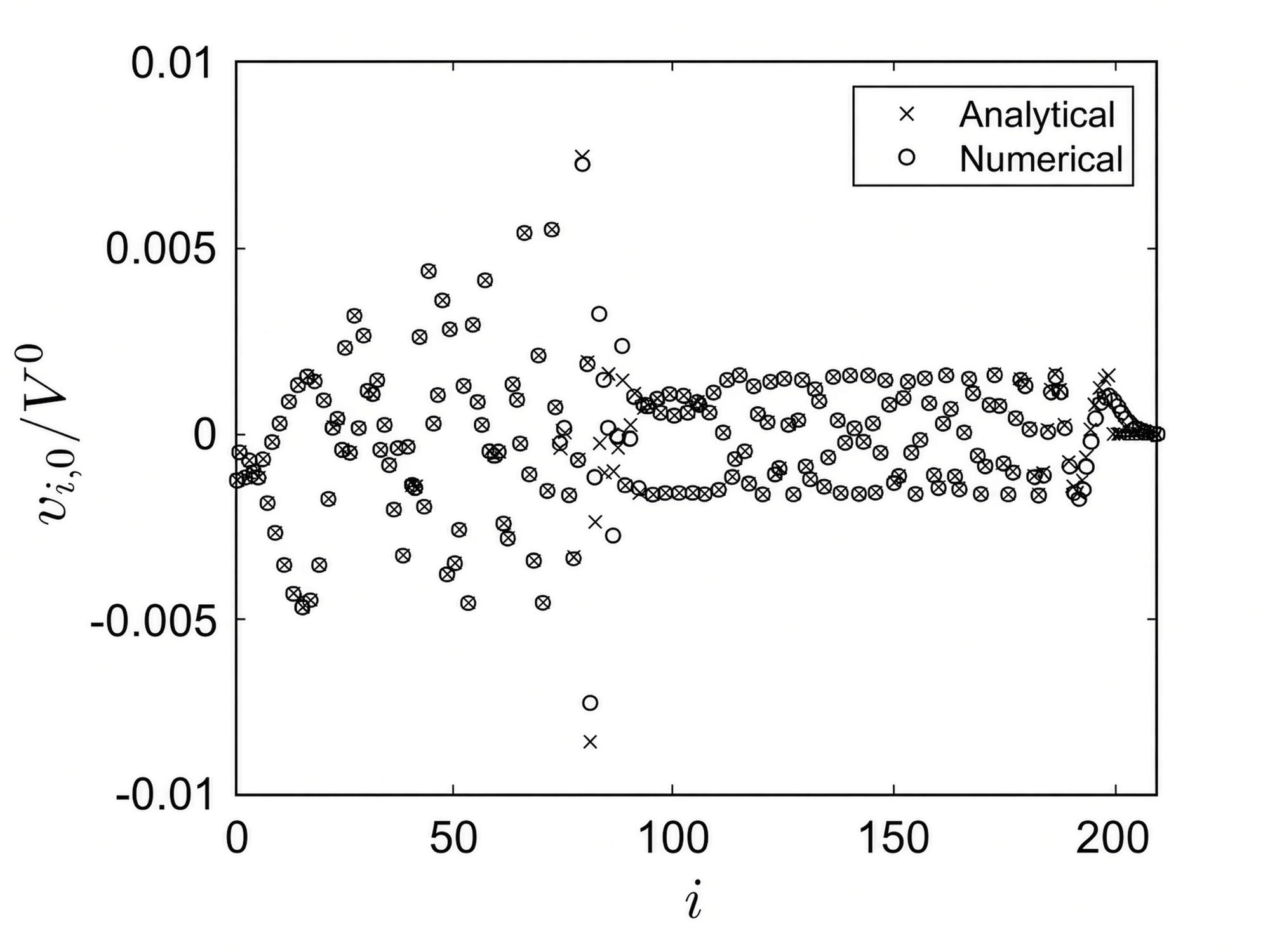}}\\A
\end{minipage}
\begin{minipage}[h!]{0.5\linewidth}
\center{\includegraphics[width=1.0\linewidth]{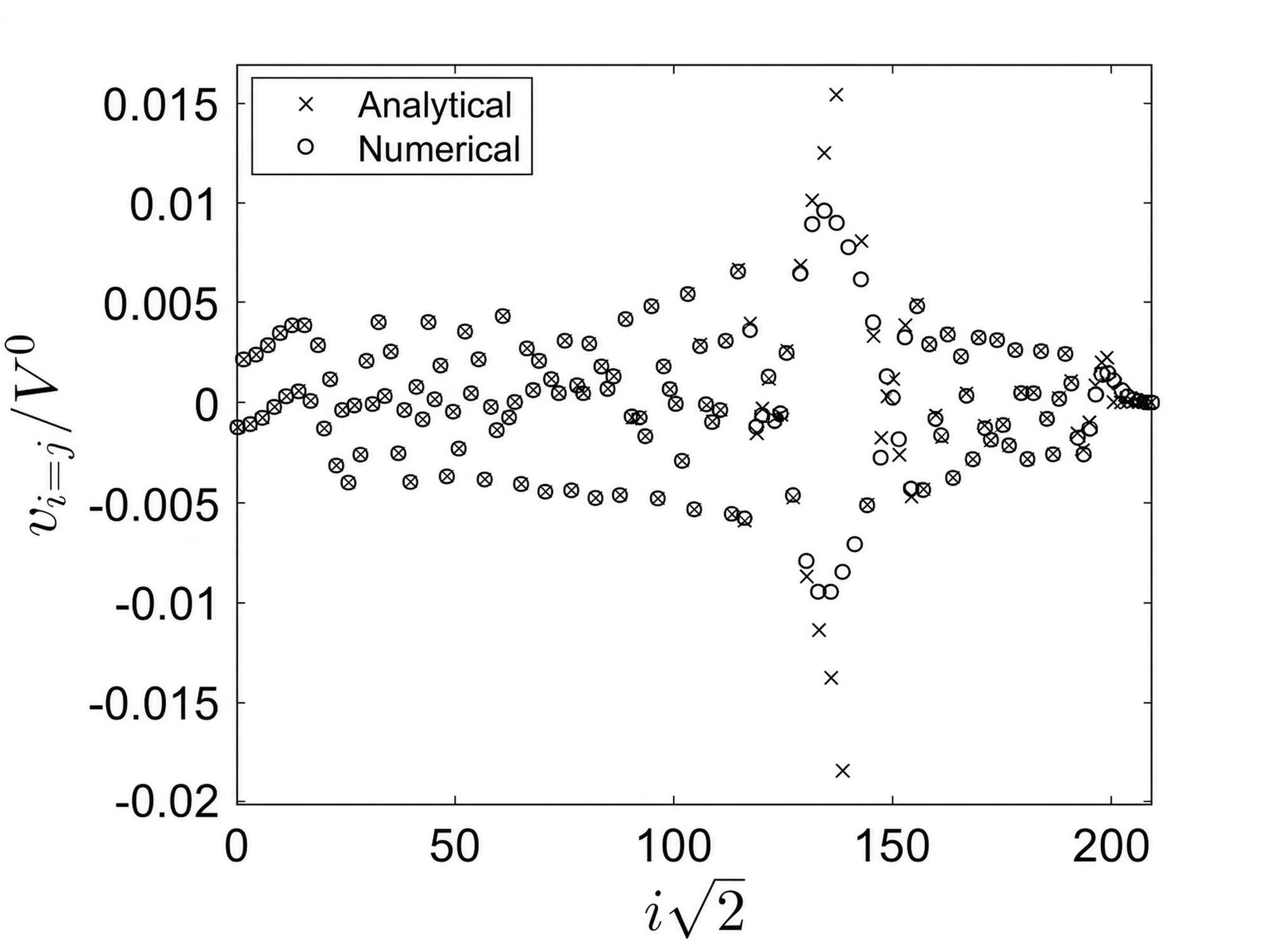} }\\B
\end{minipage}
\caption{Field of particle velocity at the main horizontal~(A) and diagonal~(B) at~$\omega_\mathrm{e}t=200$. Comparison of analytical~(Eqs.~\eqref{eq:VEL_THREE}, \eqref{eq:VEL_ONE}) and numerical solutions is shown.}
\label{fig3}
\end{figure}

\begin{figure}[h!]
\begin{minipage}[h!]{0.5\linewidth}
\center{\includegraphics[width=1.0\linewidth]{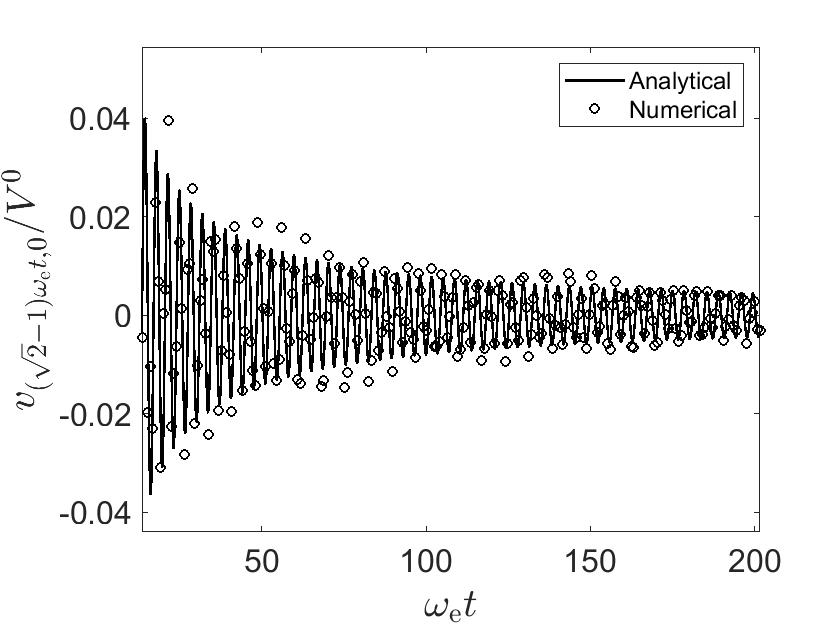}}\\A
\end{minipage}
\begin{minipage}[h!]{0.5\linewidth}
\center{\includegraphics[width=1.0\linewidth]{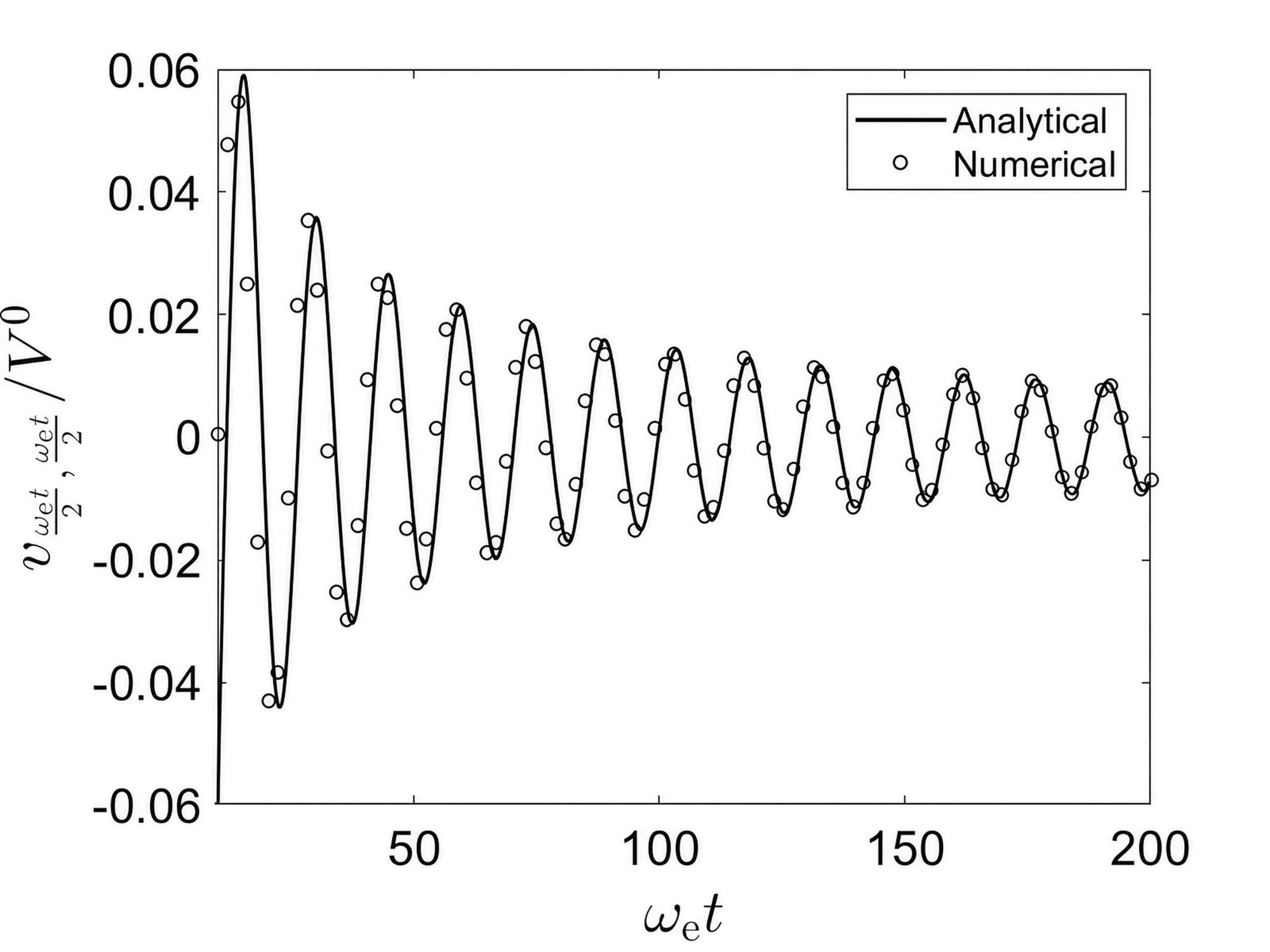} }\\B
\end{minipage}
\caption{Evolution of the velocity on the inner front, moving across the main horizontal~(A) and diagonal~(B). Comparison of analytical~(Eqs.~\eqref{VEL_FOLD_HORIZ}, \eqref{V_CUSP}) and numerical solutions is shown.}
\label{fig4}
\end{figure}

To compare the asymptotic expressions of Sect.~\ref{SECT3}, the equations of motion~\eqref{DYNEQ}--\eqref{IC} are integrated in the dimensionless form using the symplectic second-order leap-frog scheme with $N=2^{18}$ particles~($512\times 512$ grid), dimensionless time step $\omega_\mathrm{e}\Delta t = 0.02$, and periodic boundary conditions. The results are shown in Figs.~\ref{fig3} and~\ref{fig4} for points along regular rays and on the inner front, respectively.

\par \small \textit{Remark}~3. In the numerical simulation along the horizontal fold ($w=\sqrt{2}-1$, Fig.~\ref{fig4}A), the discrete site index at each output time~$\omega_\mathrm{e}t$ is chosen as~$i = \lfloor (\sqrt{2}-1)\omega_\mathrm{e}t \rfloor$; the resulting rounding offset~$|\Delta i|\le 1$ changes the Airy argument only by~$O((\omega_\mathrm{e}t)^{-1/3})$, while producing finite~$O(1)$ phase jumps between adjacent lattice sites.\\
\normalsize 
As expected, the analytical and numerical solutions presented in Fig.\ref{fig3} are in good agreement, except points in the neighborhood of the fronts. At selected points of the inner front, analytical and numerical solutions gradually reach an agreement at large times. 

\section{Discussion. Connection to Wolfe theory of phonon focusing}\label{SECT5}
We attempt to connect the results of the present work with the Wolfe theory of phonon focusing. In continuum elastodynamics, the dispersion relation~$\omega(\Vect{k}) = |\Vect{k}| v_\mathrm{ph}(\hat{\Vect{k}})/a$ is homogeneous of degree one in~$|\Vect{k}|$, where~$v_\mathrm{ph}(\hat{\Vect{k}})$ is the phase speed along direction~$\hat{\Vect{k}}=\Vect{k}/|\Vect{k}|$.
All constant-frequency surfaces are homothetic, and the slowness vector~$\Vect{\Xi}\defeq\Vect{k}/(a\omega)$ sweeps out a single frequency-independent slowness surface~\cite{Wolfe}.
The group velocity~$\mathbf{v}_g = a\nabla_{\Vect{k}}\omega$ is everywhere normal to the slowness surface and satisfies the polar reciprocity relation~$\Vect{\Xi}\cdot\mathbf{v}_g = 1$.
Smooth sheets of the slowness surface partition into convex, concave, and saddle regions according to the signs of their principal curvatures; parabolic lines of vanishing Gaussian curvature~$\mathcal{K}=0$ separate these regions and map to folds (caustics) on the group-velocity surface~\cite{Wolfe}.
For an isotropic angular distribution of wave vectors, the directional concentration of energy flux is measured by the Maris enhancement factor~\cite{Maris1971,Wolfe} defined as the ratio of solid-angle elements in wave-vector and group-velocity space:
\begin{equation}\label{eq:Maris_Wolfe}
 A_\mathrm{M} \defeq \left|\frac{\dd\Omega_{\Vect{k}}}{\dd\Omega_{\mathbf{v}_g}}\right|
 = \left|\Xi^3\,|\mathbf{v}_g|\,\mathcal{K}\right|^{-1},
\end{equation}
where~$\Xi = |\Vect{\Xi}|$ is the slowness magnitude and~$\mathcal{K}$ is the Gaussian curvature of the slowness surface (in Wolfe's notation~\cite{Wolfe}, Eq.~\eqref{eq:Maris_Wolfe} is written~$|s^3 V K|^{-1}$; we use~$\Xi$, $|\mathbf{v}_g|$, and~$\mathcal{K}$ to preserve our symbol conventions).

In the harmonic square lattice, the dispersion relation~\eqref{DISP_REL} is non-homogeneous.
Isofrequency curves~$\omega(\Vect{k})=\text{const}$ change shape continuously with frequency, progressing from circles in the isotropic long-wave limit~$|\Vect{k}|\ll 1$ to diamonds near~$\omega(\Vect{k}) = 2\omega_\mathrm{e}$.
The inner anisotropic caustic therefore originates from finite-wavelength lattice dispersion rather than continuum elastic anisotropy.
For a broadband point impulse exciting the entire Brillouin zone, the relevant geometric object is the full two-dimensional map
\begin{equation}\label{eq:full_map}
 \Vect{k} \longmapsto \nabla_{\Vect{k}}\!\left(\frac{\omega(\Vect{k})}{\omega_\mathrm{e}}\right) = \mathbf{w},
\end{equation}
whose Jacobian matrix coincides with the phase Hessian~$\boldsymbol{\mathcal{H}} = (\nabla_{\Vect{k}}\otimes\nabla_{\Vect{k}})\varphi(\Vect{k})$.
In this setting, $\det\boldsymbol{\mathcal{H}}$ determines the Gaussian curvature of the dispersion relation~$(\Vect{k},\omega(\Vect{k})/\omega_\mathrm{e})$:
\begin{equation}\label{eq:K_graph}
 \mathcal{K}_\mathrm{gr} = \frac{\det\boldsymbol{\mathcal{H}}}{\bigl(1 + |\nabla_{\Vect{k}}(\omega/\omega_\mathrm{e})|^2\bigr)^2},
\end{equation}
so saddle stationary points ($\det\boldsymbol{\mathcal{H}}<0$) lie on hyperbolic regions of the dispersion graph and the local phase maximum ($\sigma_3=-2$) lies on its locally concave cap.
Along an isofrequency curve with unit tangent~$\Vect{\tau}_\mathrm{iso}$, the signed curvature is
\begin{equation}\label{eq:kappa_iso}
 \varkappa_\mathrm{iso} = \frac{\Vect{\tau}_\mathrm{iso}^\top\boldsymbol{\mathcal{H}}\Vect{\tau}_\mathrm{iso}}{|\nabla_{\Vect{k}}(\omega/\omega_\mathrm{e})|}.
\end{equation}
On the fold curve, where~$\boldsymbol{\mathcal{H}} = \lambda\Vect{p}_\perp\otimes\Vect{p}_\perp$, Eq.~\eqref{eq:kappa_iso} yields~$\varkappa_\mathrm{iso} = \lambda(\Vect{\tau}_\mathrm{iso}\cdot\Vect{p}_\perp)^2/|\nabla_{\Vect{k}}(\omega/\omega_\mathrm{e})|$, which remains nonzero whenever~$\Vect{\tau}_\mathrm{iso}\cdot\Vect{p}_\perp\neq 0$.
Thus the fold condition~$\det\boldsymbol{\mathcal{H}}=0$ reflects degeneracy of the full two-dimensional velocity map~\eqref{eq:full_map}.
\par When the energy is uniformly distributed among wave numbers, the geometric density of rays in the two-dimensional observation-velocity plane is written as
\begin{equation}\label{eq:ray_density}
 \rho(w,\alpha) = \int_{\Vect{k}}
  \delta\!\left(w\Vect{e} - \nabla_{\Vect{k}}\frac{\omega(\Vect{k})}{\omega_\mathrm{e}}\right) \dd \Vect{k}
 = \frac{1}{4\pi^2}\sum_s \frac{1}{|\det\boldsymbol{\mathcal{H}}_s|}.
\end{equation}
On each regular ray, Eq.~\eqref{eq:stat_phase_I} gives the complex wave amplitude~$|B_s| = (2\pi\omega_\mathrm{e}t\sqrt{|\det\boldsymbol{\mathcal{H}}_s|})^{-1}$.
Multiplying the squared regular-ray amplitude by~$4\pi^2(\omega_\mathrm{e}t)^2$ recovers the inverse Jacobian determinant:
\begin{equation}\label{eq:regular_F_analogy}
 4\pi^2(\omega_\mathrm{e}t)^2 |B_s|^2 = \frac{1}{|\det\boldsymbol{\mathcal{H}}_s|}.
\end{equation}
In the two-dimensional dispersive lattice, $|\det\boldsymbol{\mathcal{H}}_s|^{-1}$ is therefore the direct counterpart of the Maris enhancement factor~\eqref{eq:Maris_Wolfe}, measuring the compression of wave-vector area into velocity-space area for branch~$s$. On the other hand, \eqref{eq:ray_density} is related to the slow component of the kinetic temperature, which is defined analogously to~\cite{Gavrilov2022} for the one-dimensional harmonic chain. This quantity decays as~$t^{-2}$ at the points along regular rays, as~$t^{-5/3}$ at folds and as~$t^{-3/2}$ at the cusp.
\par We write any local oscillatory contribution to the integral~$I$ in Eq.~\eqref{eq:integral} in envelope form~$I_\mathrm{loc} \defeq e^{\ii\vartheta}B$, where~$\vartheta$ is the fast phase and~$B$ includes the temporal decay.
Motivated by Eq.~\eqref{eq:regular_F_analogy}, define the effective wave enhancement factor
\begin{equation}\label{eq:Feff_def}
 F_\mathrm{eff}(\omega_\mathrm{e}t,w,\alpha)\defeq 4\pi^2(\omega_\mathrm{e}t)^2 |B|^2.
\end{equation}
On a single regular branch, Eq.~\eqref{eq:Feff_def} reproduces the time-independent geometric factor~$F_\mathrm{eff} = |\det\boldsymbol{\mathcal{H}}_s|^{-1}$.

Substituting the uniform fold profile~\eqref{eq:Airy_profile_I} into Eq.~\eqref{eq:Feff_def} gives the finite effective enhancement factor across the smooth fold:
\begin{equation}\label{eq:Ff_eff_profile}
 F_{f,\mathrm{eff}}(\omega_\mathrm{e}t,w,\alpha)
 = \frac{2\pi\mathcal{L}_\mathrm{f}(\kappa_\mathrm{f})^2}{|\lambda(\kappa_\mathrm{f})|}(\omega_\mathrm{e}t)^{1/3}\Ai^2(\mathcal{Z})\sim (\omega_\mathrm{e}t)^{1/3}.
\end{equation}
Similarly, substituting the Pearcey profile~\eqref{eq:Pearcey_profile} into Eq.~\eqref{eq:Feff_def} gives the finite effective enhancement factor near and at the diagonal cusp:
\begin{equation}\label{eq:Fc_eff}
 F_{\mathrm{c},\mathrm{eff}}(\omega_\mathrm{e}t,w,\alpha) = \frac{4}{\pi}(\omega_\mathrm{e}t)^{1/2}|\mathcal{P}(X,Y)|^2\sim (\omega_\mathrm{e}t)^{1/2}.
\end{equation}
The effective factor~$F_\mathrm{eff}$ quantifies the finite wave-resolved intensity at any finite time~$t$, whereas the factor~$|\det\boldsymbol{\mathcal{H}}|^{-1}$ diverges pointwise on the caustic.
In an experiment or simulation employing a detector of finite spatial aperture and finite time window, the measured intensity reflects the local wave profile whenever the detector aperture resolves the caustic layer width ($O((\omega_\mathrm{e}t)^{1/3})$ lattice sites across the fold, and~$O((\omega_\mathrm{e}t)^{1/4})\times O((\omega_\mathrm{e}t)^{1/2})$ sites at the cusp), making~$F_\mathrm{eff}$ the relevant peak concentration measure at finite observation times.

\section{Conclusions}

We have investigated wave propagation generated by a point velocity impulse in a harmonic square lattice.
Behind the inner front ($\mathcal{D}<0$, with~$\mathcal{D}$ defined in Eq.~\eqref{DISCRIMINANT}), the large-time velocity field is a superposition of three distinct propagating wave groups, given by Eq.~\eqref{eq:VEL_THREE}, whereas between the inner and acoustic fronts only a single wave group propagates, given by Eq.~\eqref{eq:VEL_ONE}.
Along the inner caustic, the velocity field is governed by the uniform Airy profile~\eqref{eq:Airy_profile_v} in the neighborhood of the smooth fold, reducing to Eq.~\eqref{VEL_FOLD} on the fold itself, and by the uniform Pearcey profile~\eqref{VEL_NEAR_CUSP} near the diagonal corner, reducing to Eq.~\eqref{V_CUSP} at the cusp.
These explicit expressions provide a reference analytical solution for ballistic heat transport in a square lattice driven either by an instantaneous thermal pulse or by an external heat source.
\par The asymptotic procedure for moving fronts developed here, extending the approach of~\cite{Gavrilov2022}, carries over directly to more realistic crystal lattices, including graphene, GaN, and uranium dioxide.
For such lattices, the large-time lattice response can be constructed following the framework of Sect.\ref{SECT3}, starting from the universal stationarity condition~\eqref{STAT_POINT_EQ}.
However, the stationarity equations and critical curves of complex lattices generally require numerical root-finding and continuation; this must be taken into account.
\par The author is grateful to S.N. Gavrilov, V.A. Kuzkin and E.V. Shishkina for useful discussions.


\begin{thebibliography}{99}

\bibitem{MezhovDeglin1966}
Mezhov-Deglin, L. Measurement of the thermal conductivity of crystalline He4. Sov. Phys. JETP, 22(1), 47-56.~(1966)

\bibitem{MezhovDeglin1967}
Mezhov-Deglin, L. Influence of dimensions on the thermal conductivity of crystalline 4He samples. Sov. Phys. JETP, 25, 568~(1967)

\bibitem{Ackerman1966}
Ackerman, C. C., Bertman, B., Fairbank, H. A., Guyer, R. A. Second sound in solid helium. Physical Review Letters, 16(18), 789~(1966)

\bibitem{Zholonko1992}
Antsygina, T. N., Gorodilov, B. Y., Zholonko, N. N., Krivchikov, A. I., Manzhelii, V. G., Slyusarev, V. A. Heat transfer in dilute solid solutions of neon in parahydrogen. Soviet Journal of Low Temperature Physics, 18(4), 283-287~(1992)

\bibitem{VonGutfeld1964}
Von Gutfeld, R. J., Nethercot Jr, A. H. Heat pulses in quartz and sapphire at low temperatures. Physical Review Letters, 12(23), 641~(1964)

\bibitem{McNelly1970}
McNelly, T. F., Rogers, S. J. et al. Heat pulses in NaF: onset of second sound. Physical Review Letters, 24(3), 100~(1970)

\bibitem{Wolfe} Wolfe, J. P. Imaging phonons: Acoustic wave propagation in solids. Cambridge University Press~(1998)

\bibitem{HurleyWolfe}
Hurley, D. C., Wolfe, J. P. Phonon focusing in cubic crystals. Physical Review B, 32(4), 2568~(1985)

\bibitem{Maris1971}
Maris, H. J. Enhancement of heat pulses in crystals due to elastic anisotropy. The Journal of the Acoustical Society of America, 50(3B), 812-818~(1971)

\bibitem{Baimova2024}
Baimova, J. A., Bessonov, N. M., Krivtsov, A. M., Trunova, I. N. Energy dispersion of localized disturbance in continuum and discrete media. Physical Review E, 110(6), 065004~(2024)

\bibitem{KuzkinKrivtsov}
Kuzkin, V. A., Krivtsov, A. M. Fast and slow thermal processes in harmonic scalar lattices. Journal of Physics: Condensed Matter, 29(50), 505401~(2017)

\bibitem{Kuzkin2019}
Kuzkin, V. A. Unsteady ballistic heat transport in harmonic crystals with polyatomic unit cell. Continuum Mechanics and Thermodynamics, 31(6), 1573--1599~(2019)


\bibitem{GavrilovKrivtsov2020}
Gavrilov, S. N., Krivtsov, A. M. Steady-state kinetic temperature distribution in a two-dimensional square harmonic scalar lattice lying in a viscous environment and subjected to a point heat source. Continuum Mechanics and Thermodynamics, 32(1), 41--61~(2020)

\bibitem{GavrilovKrivtsov2022}
Gavrilov, S. N., Krivtsov, A. M. Steady-state ballistic thermal transport associated with transversal motions in a damped graphene lattice subjected to a point heat source. Continuum Mechanics and Thermodynamics, 34(1), 297-319~(2021)

\bibitem{Gavrilov2022}
Gavrilov, S. N. Discrete and continuum fundamental solutions describing heat conduction in a 1D harmonic crystal: Discrete-to-continuum limit and slow-and-fast motions decoupling. International Journal of Heat and Mass Transfer, 194, 123019~(2022)

\bibitem{Gavrilov2023}
Shishkina, E. V., Gavrilov, S. N. Unsteady ballistic heat transport in a 1D harmonic crystal due to a source on an isotopic defect. Continuum Mechanics and Thermodynamics, 35(2), 431--456~(2023)

\bibitem{Gavrilov2024} Gavrilov, S. N., Shishkina, E. Non-stationary elastic wave scattering and energy transport in a one-dimensional harmonic chain with an isotopic defect. Continuum Mechanics and Thermodynamics, 36(3), 699-724~(2024)


\bibitem{Liazhkov2026}
Liazhkov, S. D. Wave propagation in a force-driven semi-infinite harmonic chain on an elastic substrate. ZAMM---Journal of Applied Mathematics and Mechanics, 106(9), e70586~(2026)


\bibitem{Schultz1998}
Schultz, P. The wave equation on the lattice in two and three dimensions. Communications on Pure and Applied Mathematics: A Journal Issued by the Courant Institute of Mathematical Sciences, 51(6), 663-695~(1998)

\bibitem{CueninIkromov2021}
Cuenin, J. C., Ikromov, I. A. Sharp time decay estimates for the discrete Klein–Gordon equation. Nonlinearity, 34(11), 7938-7962~(2021)

\bibitem{BiChengHua}
Bi, C., Cheng, J., Hua, B. The wave equation on lattices and oscillatory integrals. arXiv:2312.04130~(2023)


\bibitem{TrunovaKuzkin2025}
Trunova, I. N., Kuzkin, V. A. Ballistic thermoelasticity of nonlinear chains under thermal shock. Physical Review E, 111(1), 014227~(2025)

\bibitem{Slepyan}
L. I. Slepyan, Nonstationary Elastic Waves, Sudostroenie, Leningrad~(1972)~(in Russian)

\bibitem{Whitham}
Whitham, G. B. Linear and nonlinear waves. John Wiley \& Sons~(1974)

\bibitem{Fedoryuk}
Fedoryuk, M. V. The Saddle-Point Method. Nauka, Moscow~(1977) (in Russian)

\bibitem{Wong} Wong, R. Asymptotic approximations of integrals. Academic Press~(1989)


\bibitem{Arnold}
Arnold, V. I. Catastrophe theory (G. S. Wassermann \& R. K. Thomas, Trans.; 3rd ed.). Springer-Verlag~(1992)

\bibitem{ArnoldGZV}
Arnold, V. I., Gusein-Zade, S. M., Varchenko, A. N. Singularities of differentiable maps: Volume I: The classification of critical points, caustics and wave fronts (I. Porteous, Trans.). Birkhäuser~(1985)

\end{thebibliography}
\end{document}